\documentclass[aps,prl,reprint,floatfix,amsmath,amssymb,nofootinbib,preprintnumbers]{revtex4-2}
\usepackage{bm,graphicx}
\usepackage{amsmath,amssymb}
\usepackage{mathtools}
\usepackage{physics}
\usepackage[hidelinks]{hyperref}
\hypersetup{pdfauthor={Rin Takada},pdftitle={Perturbative Confinement Driven by Debye Screening in Reflection-Twisted Yang-Mills Theories}}
\graphicspath{{fig/}}
\newcommand{\prlsec}[1]{\textit{#1}.---\ignorespaces}
\newcommand{\diag}{\operatorname{diag}}
\newcommand{\dmod}{\mathrm{mod}\;}
\newcommand{\Cl}{\operatorname{Cl}}
\newcommand{\gr}[1]{\vcenter{\hbox{\includegraphics{#1}}}}
\newcommand{\sumint}{\mathop{\textstyle\sum}\hspace{-1.05em}\int}

\newcommand{\SMwhere}{See the Supplemental Material below}
\begin{document}
\preprint{RESCEU-42/26}
\title{Perturbative Confinement Driven by Debye Screening\texorpdfstring{\\}{ }in Reflection-Twisted Yang-Mills Theories}
\author{Rin Takada}
\email{Contact author: takada-rin@resceu.s.u-tokyo.ac.jp}
\affiliation{Research Center for the Early Universe (RESCEU), Graduate School of Science, The University of Tokyo, 7-3-1 Hongo, Bunkyo, Tokyo 113-0033, Japan}
\begin{abstract}
We consider thermal two-color Yang-Mills theory with a spatial reflection in the boundary conditions.
On the reflection plane, the confined and deconfined phases are then degenerate at one loop.
Debye screening stabilizes each phase with the same strength.
At two loops, it lifts the degeneracy in favor of confinement.
It also supplies the confining force.
On the plane, each further Debye length between a static quark and antiquark costs a free energy equal to the temperature, up to the distance where perturbation theory fails.
\end{abstract}
\maketitle

\prlsec{Introduction}
Color confinement is an outstanding problem of quantum chromodynamics (QCD)~\cite{Wilson,KO,Gribov,Zwanziger}.
In pure Yang-Mills theory, its criterion is the free energy of a static quark-antiquark pair: with increasing separation, it grows without bound in the confined phase but saturates in the deconfined phase~\cite{Polyakov,Susskind,tHooft,McLerranSvetitsky,SY}.
In the quark-gluon plasma (QGP)~\cite{CollinsPerry,CabibboParisi,Shuryak}, the surrounding color charges cancel the color-electric field of the pair beyond the Debye length.
This Debye screening weakens the binding of quarkonium, a bound state of a heavy quark and antiquark: once the Debye length falls below the radius of a $J/\psi$ meson, the charm quark and antiquark no longer bind, so the formation of the QGP in heavy-ion collisions was predicted to suppress $J/\psi$ production~\cite{MatsuiSatz}, as the NA50 Collaboration observed at the SPS~\cite{NA50}.
Since screening also stops the growth of the pair free energy, Debye screening is regarded as the physical origin of deconfinement at high temperature~\cite{FS}.

At high temperature, asymptotic freedom~\cite{GW,Politzer} makes the coupling small~\cite{CollinsPerry}, so we can study this connection by computing the Polyakov loop potential perturbatively.
In pure Yang-Mills theory, the one-loop result is the Gross-Pisarski-Yaffe-Weiss (GPY-W) potential~\cite{GPY,Weiss}.
Its minimum is the deconfined phase, and its curvature there is the squared Debye mass: Debye screening stabilizes the deconfined phase~\cite{FS}.
The confined phase appears only at low temperature, where the coupling is large and perturbation theory breaks down.

A way around this difficulty is to insert a symmetry operator into the partition function, which changes the boundary conditions of the fields and can thereby change the phase structure at high temperature~\cite{tHooftTwist,KronfeldWiese,Kouno,Iritani,Dunne,Mages}.
Known examples are an imaginary chemical potential~\cite{RW} and the fermion parity of adjoint fermions~\cite{KYY,UnsalPRL} for internal symmetries, and an imaginary angular velocity~\cite{CFS} for a spacetime symmetry.
In this Letter, we insert a spatial reflection into the partition function of thermal $SU(2)$ Yang-Mills theory.
On the reflection plane, the confined and deconfined phases then become degenerate minima of the one-loop Polyakov loop potential: Debye screening stabilizes the two phases equally.
Equal curvature at the minima, however, does not guarantee equal depth beyond one loop.
At two loops, Debye screening lifts the degeneracy in favor of confinement.
It also supplies the confining force: the free energy of a static quark-antiquark pair on the plane rises linearly, with a slope equal to the temperature times the Debye mass.
Debye screening, which weakens quarkonium binding in the QGP, thus drives confinement on the reflection plane.

Several mechanisms are known to stabilize the confined phase at weak coupling, a phenomenon called perturbative confinement~\cite{FS}.
Adjoint fermions with periodic boundary conditions reverse the sign of the GPY-W potential~\cite{Hosotani,Meisinger,KYY,UnsalPRL,Myers,Cossu,DunneUnsal}, and a double-trace deformation of the action stabilizes the confined phase directly~\cite{UnsalYaffe,ShifmanUnsal}.
In QCD with $N_f=N_c$ fundamental quarks under flavor-twisted boundary conditions and one periodic adjoint fermion, the one-loop potential leaves many minima degenerate for $N_c>2$, and the two-loop potential selects the one that preserves the color-flavor center symmetry~\cite{KanazawaUnsal,Unsal}.
Even pure Yang-Mills theory confines at one loop at imaginary angular velocity~\cite{CFS,CFS2,ZXH} or imaginary acceleration~\cite{ChenAccel}.
To our knowledge, this Letter reports the first perturbative confinement induced at two loops in pure Yang-Mills theory.

\prlsec{Reflection twist and center symmetry}
Let $\hat R_z$ be the unitary operator for the spatial reflection $R_z\colon(x,y,z)\mapsto(x,y,-z)$.
In pure $SU(2)$ Yang-Mills theory at temperature $T=1/\beta$, we define the reflection-twisted partition function
\begin{equation}
 Z_R=\Tr_{\rm phys}\bigl(\hat R_z\mathrm e^{-\beta\hat H}\bigr),\qquad
 F_R=-T\ln Z_R.
 \label{eq:ZR}
\end{equation}
The reflection twists the boundary condition of the gluon field:
\begin{equation}
 A_\mu(\tau+\beta,R_z\bm x)
  ={(R_z)_\mu}^{\nu} A_\nu(\tau,\bm x),
 \label{eq:gauge}
\end{equation}
with ${(R_z)_\mu}^{\nu}=\diag(1,1,1,-1)$.
Applying Eq.~\eqref{eq:gauge} twice gives $A_\mu(\tau+2\beta,\bm x)=A_\mu(\tau,\bm x)$: the period of the gluon field is $2\beta$, not $\beta$.
We call the spacetime with period $2\beta$ the double cover and write $T'\coloneqq T/2$ for the corresponding temperature.

\begin{figure}[t]
 \centering
 \includegraphics[width=\columnwidth]{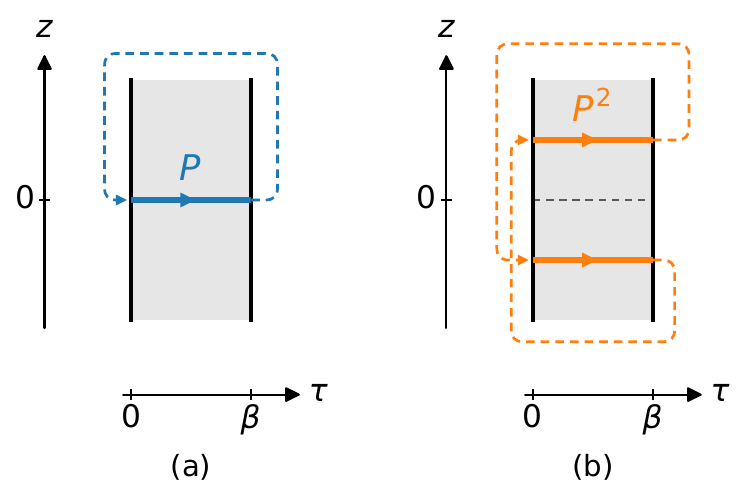}
 \caption{Wilson lines in the imaginary-time direction for a uniform background. (a) On the reflection plane, the line closes after $\beta$ and gives the Polyakov loop $P$. (b) Elsewhere, it closes after $2\beta$ and gives $P^2$.}
 \label{fig:geometry}
\end{figure}

On the reflection plane $z=0$, a Wilson line in the imaginary-time direction closes after $\beta$ and gives the Polyakov loop $P$ [Fig.~\ref{fig:geometry}(a)].
Away from the plane, it reaches the mirror point after $\beta$ and closes only after $2\beta$ [Fig.~\ref{fig:geometry}(b)].
A gauge transformation $\Omega(\tau,\bm x)\in SU(2)$ with $\Omega(\tau+\beta,R_z\bm x)=-\Omega(\tau,\bm x)$ preserves Eq.~\eqref{eq:gauge}.
This center transformation maps the fundamental Polyakov loop on the plane, $L\coloneqq\tfrac12\tr P$, to $-L$, so that $\expval{L}$ is an order parameter for center symmetry.

\prlsec{One loop: degeneracy}
Let $g$ be the gauge coupling.
For the uniform background $\bar A_\tau=\phi\sigma^3/(2g\beta)$ and $\bar A_i=0$, $P=\diag(\mathrm e^{\mathrm i\phi/2},\mathrm e^{-\mathrm i\phi/2})$, so that $L=\cos(\phi/2)$.
The background $P_{\rm c}=\diag(\mathrm i,-\mathrm i)$ at $\phi=\pi$ corresponds to the confined phase, $L=0$, and $\pm P_{\rm d}=\pm\bm1$ at $\phi=0,2\pi$ to the deconfined phase, $L=\pm1$.

With the conventional boundary condition, in the background-field Feynman gauge~\cite{Abbott,GPY}, the four components of the gluon fluctuation $a_\mu$ and the Faddeev-Popov ghosts share the operator $-\bar D^2$, where $\bar D_\mu$ is the adjoint covariant derivative.
Gaussian integration gives the one-loop Polyakov loop potential~\cite{GPY,Weiss}
\begin{align}
 V_{\text{GPY-W}}(T,P)&\coloneqq\frac TV\biggl(\frac12\cdot4-1\biggr)\Tr_\beta\ln(-\bar D^2)\notag\\
 &=\frac{4\pi^2T^4}{3}
  \biggl[B_4\biggl(\biggl(\frac{\phi}{2\pi}\biggr)_{\dmod1}\biggr)-\frac1{60}\biggr],
 \label{eq:gpy}
\end{align}
where $\Tr_\beta$ runs over functions of period $\beta$, $V$ is the spatial volume, $B_4(x)=x^2(1-x)^2-\tfrac1{30}$ is the fourth Bernoulli polynomial, and $(x)_{\dmod1}$ is the fractional part of $x$.
The curvature at the minima $\pm P_{\rm d}$ gives the squared Debye mass $m_E^2=2g^2T^2/3$~\cite{GPY,WeissQ}.

We now turn to the reflection-twisted theory.
Define $(\mathsf Sa_\mu)(\tau,\bm x)\coloneqq a_\mu(\tau+\beta,R_z\bm x)$.
Equation~\eqref{eq:gauge} then reads $R_z\mathsf Sa=a$, and the ghost and antighost satisfy $\mathsf Sc=c$ and $\mathsf S\bar c=\bar c$.
Since $\mathsf S^2=1$ on the double cover, the projectors $\tfrac12(1+R_z\mathsf S)$ and $\tfrac12(1+\mathsf S)$ select the functions of period $2\beta$ that obey these conditions.
Inserting them into the traces gives the one-loop free energy
\begin{align}
 F_R^{(1)}
 &=\frac T2\biggl(\frac12\cdot4-1\biggr)\Tr_{2\beta}\ln(-\bar D^2)\notag\\
 &\quad+\frac T2\biggl(\frac12\tr R_z-1\biggr)\Tr_{2\beta}\bigl[\mathsf S\ln(-\bar D^2)\bigr].
 \label{eq:proj}
\end{align}
\begin{figure}[t]
 \centering
 \includegraphics[width=\columnwidth]{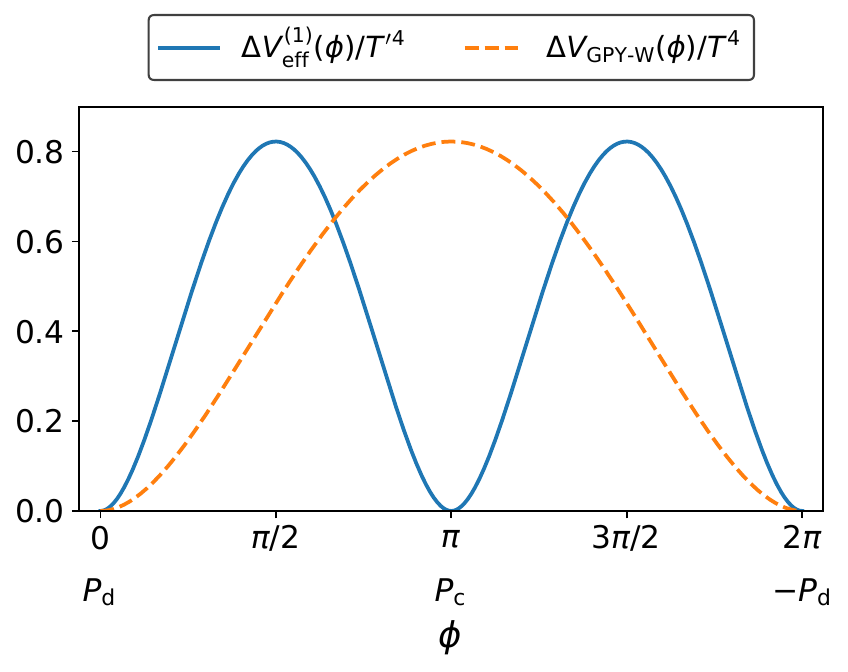}
 \caption{One-loop Polyakov loop potentials of pure $SU(2)$ Yang-Mills theory with the conventional [Eq.~\eqref{eq:gpy}] and reflection-twisted [Eq.~\eqref{eq:cover}] boundary conditions. $\Delta$ denotes the difference from $\phi=0$.}
 \label{fig:glue}
\end{figure}
\begin{figure*}[t]
 \centering
 \includegraphics[width=0.86\textwidth]{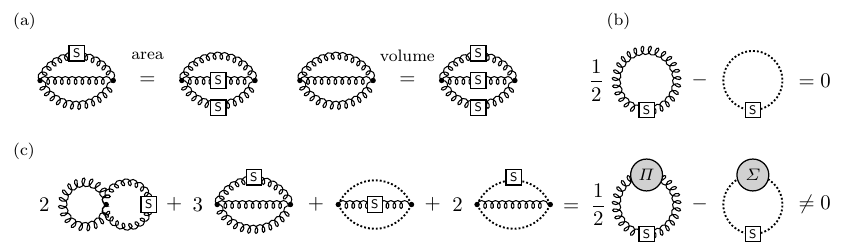}
 \caption{Feynman graphs of the reflection-twisted theory. Curly lines are gluons, dotted lines are ghosts, and a box marks a line that carries $\mathsf S$ [Eq.~\eqref{eq:prop}]. (a) Graphs with one or two $\mathsf S$ give the area term; those with none or three give the volume term. (b) One-loop area term [Eq.~\eqref{eq:proj}]. (c) Graphs with one $\mathsf S$ and the self-energies they contain [Eq.~\eqref{eq:insert}].}
 \label{fig:graphs}
\end{figure*}
The first term contains no $\mathsf S$ and is proportional to the spatial volume $V$.
The second contains one $\mathsf S$ and is proportional to the area $A$ of the reflection plane.
We call them the volume term and the area term.
The area term vanishes at one loop [Fig.~\ref{fig:graphs}(b)].

The volume term follows from Eq.~\eqref{eq:gpy} with $T\to T'$ and $\beta\to2\beta$.
Since the Wilson line of Fig.~\ref{fig:geometry}(b) is $P^2$, the Polyakov loop potential $V_{\rm eff}^{(1)}\coloneqq F_R^{(1)}/V$ is~\cite{SM}
\begin{align}
 V_{\rm eff}^{(1)}
 &=\frac{T'}V\Tr_{2\beta}\ln(-\bar D^2)
 =V_{\text{GPY-W}}(T',P^2)\notag\\
 &=\frac{\pi^2T^4}{12}
  \biggl[B_4\biggl(\biggl(\frac{\phi}{\pi}\biggr)_{\dmod1}\biggr)-\frac1{60}\biggr].
 \label{eq:cover}
\end{align}
Equation~\eqref{eq:cover} depends on $P$ only through $P^2$, and its minima are the center elements $P^2=\pm\bm1$: the deconfining backgrounds $\pm P_{\rm d}$ and the confining background $P_{\rm c}$.
The two phases are therefore degenerate at one loop (Fig.~\ref{fig:glue}).

The center transformation of the reflection-twisted theory only interchanges $P_{\rm d}$ and $-P_{\rm d}$.
The backgrounds $P_{\rm c}$ and $P_{\rm d}$ are nevertheless degenerate because the volume term is the potential of conventional Yang-Mills theory with period $2\beta$, whose center symmetry, the invariance under $P^2\mapsto-P^2$, interchanges $P_{\rm d}^2=\bm1$ and $P_{\rm c}^2=-\bm1$.
The potential therefore has the same value and curvature at all three minima, and hence the same squared Debye mass $m_E^{\prime\,2}=2g^2T'^2/3=g^2T^2/6$.
Debye screening stabilizes the confined phase just as strongly as the deconfined phase.

\prlsec{Two loops: perturbative confinement}
In conventional Yang-Mills theory, the two-loop correction merely rescales the one-loop potential and does not change its shape~\cite{BGKP1,Belyaev,BGKP2,KA,DGKA,KNPS}.

On the double cover, the fields that obey $R_z\mathsf Sa=a$, $\mathsf Sc=c$, and $\mathsf S\bar c=\bar c$ have the propagators
\begin{align}
 \expval{a_\mu(x)a_\nu(y)}&=\delta_{\mu\nu}G(x,y)+(R_z)_{\mu\nu}G(x,\mathsf Sy)\notag\\
 &=\gr{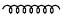}+\gr{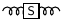},\notag\\
 \expval{c(x)\bar c(y)}&=G(x,y)+G(x,\mathsf Sy)\notag\\
 &=\gr{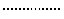}+\gr{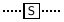},
 \label{eq:prop}
\end{align}
where $G=(-\bar D^2)^{-1}$ is the propagator of the conventional theory with period $2\beta$, $\mathsf Sy$ is the mirror point of $y$, and a box marks a line that carries $\mathsf S$.

A graph without $\mathsf S$ is proportional to the volume, and a graph with one $\mathsf S$ to the area.
In graphs with two three-point vertices, moving a vertex to its mirror point shows that graphs with three $\mathsf S$ equal those with none, while graphs with two $\mathsf S$ equal those with one [Fig.~\ref{fig:graphs}(a)].
The volume term stays degenerate to all orders, protected by the center symmetry of the conventional theory with period $2\beta$.
Only the two-loop area term $A\,V_{\rm plane}$ can lift the degeneracy.

Removing the line with $\mathsf S$ from a graph with one $\mathsf S$ leaves a one-loop self-energy of the conventional theory at $T'$: the gluon self-energy $\varPi_{\mu\nu}$ or the ghost self-energy $\varSigma$ [Fig.~\ref{fig:graphs}(c)].
The two-loop area term is therefore the second term of Eq.~\eqref{eq:proj} with one self-energy inserted, according to $\ln(-\bar D^2+\varPi)=\ln(-\bar D^2)+\varPi/(-\bar D^2)+\cdots$:
\begin{equation}
 A\,V_{\rm plane}=\frac T4\Tr_{2\beta}\biggl[\mathsf S\,\frac{\tr(R_z\varPi)-2\varSigma}{-\bar D^2}\biggr],
 \label{eq:insert}
\end{equation}
where $\tr$ runs over the vector index.

We evaluate Eq.~\eqref{eq:insert} at the degenerate minima.
The eigenfunctions of $-\bar D^2$ are the plane waves $\psi=\mathrm e^{\mathrm i\pi nT\tau+\mathrm i\bm k\cdot\bm x}$ of period $2\beta$ with $n\in\mathbb Z$.
For the fluctuation $a_\mu=\sum_ia_\mu^i\sigma^i/2$, $\bar D_\tau a_\mu=\partial_\tau a_\mu-\mathrm ig[\bar A_\tau,a_\mu]$ with $\bar A_\tau\propto\sigma^3$ and $[\sigma^3,\sigma^1\pm\mathrm i\sigma^2]=\pm2(\sigma^1\pm\mathrm i\sigma^2)$, so that the eigenvalue on the neutral component $\sigma^3$ ($h=0$) and on the charged components $\sigma^1\pm\mathrm i\sigma^2$ ($h=\pm1$) is $K^2$ with $K=((\pi n-h\phi)T,\bm k)$.
Since $\psi(\mathsf Sx)=(-1)^n\mathrm e^{-2\mathrm ik_zz}\psi(x)$, the integral over $x$ and $y$ gives $A$, and $\int\dd z\;\mathrm e^{-2\mathrm ik_zz}=\pi\delta(k_z)$ with $\int\dd k_z\,\pi\delta(k_z)/(2\pi)=\tfrac12$ gives, for any $f$ with eigenvalue $f(K)$ on $\psi$,
\begin{equation}
 \Tr_{2\beta}[\mathsf Sf]
 =\frac A2\sum_{h,n}(-1)^n\!\int\!\frac{\dd^2k_\parallel}{(2\pi)^2}\,f(K)\big|_{k_z=0}.
 \label{eq:traces}
\end{equation}
Equation~\eqref{eq:insert} is $T/4$ times Eq.~\eqref{eq:traces} with $f(K)=B(K)/K^2$, where $B(K)\coloneqq\tr[R_z\varPi(K)]-2\varSigma(K)$ is the self-energy in momentum space.
At the minima, $h\phi/\pi$ is an integer.
Relabeling $n\to n+h\phi/\pi$ then removes the background from the momentum, $K\to(\pi nT,\bm k_\parallel,0)$, and turns $(-1)^n$ into $(-1)^n\mathrm e^{\mathrm ih\phi}$.
Only the sign $\mathrm e^{\mathrm ih\phi}$ retains the background:
\begin{align}
 V_{\rm plane}(P)&=\sigma\sum_{h=0,\pm1}\mathrm e^{\mathrm ih\phi}=\sigma\tr_{\rm adj}P,
 \label{eq:tradj}\\
 \sigma&\coloneqq\frac T8\sum_{n\in\mathbb Z}(-1)^n\!\int\!\frac{\dd^2k_\parallel}{(2\pi)^2}\;\frac{B(K)}{K^2}.
 \label{eq:em-sigma}
\end{align}
End~Matter gives
\begin{equation}
 B(K)=16g^2\sumint_Q\frac{p_z^2}{Q^2(Q+K)^2},
 \label{eq:em-B}
\end{equation}
where $Q=(2\pi mT',\bm p)$ and the sum-integral denotes $T'\sum_m\int\dd^3p/(2\pi)^3$.
The factor $\mathrm e^{\mathrm ih\phi}$ is the parity under the reflection of the static ($\tau$-independent) component of $a_\tau$, the static electric field: at $\pm P_{\rm d}$, all three components are even, whereas at $P_{\rm c}$, the two charged components are odd.
Hence $\tr_{\rm adj}P$ is $3$ for $\pm P_{\rm d}$ and $-1$ for $P_{\rm c}$.
Before evaluating a single integral, we have reduced the comparison of the phases to the sign of $\sigma$.

To evaluate $\sigma$, we split the self-energy into its thermal and zero-temperature parts and write $\sigma=\sigma_{\rm s}+\sigma_{\rm ns}+\sigma_{\rm vac}$: the contributions of the static ($n=0$) thermal, the nonstatic ($n\neq0$) thermal, and the zero-temperature self-energy.
The thermal self-energy of the static electric field approaches the squared Debye mass $m_E^{\prime\,2}$ at small momentum, so that $\sigma_{\rm s}$ diverges logarithmically in the infrared.
The Debye resummation~\cite{Shuryak,Kapusta} cuts off the divergence at $\norm{\bm k_\parallel}\sim m_E'$, and the static electric modes with $m_E'\ll\norm{\bm k_\parallel}\ll T'$ give the positive logarithm $\ln(T'/m_E')$.
Summing the three parts (End~Matter), we find
\begin{equation}
 \sigma=\frac{Tm_E^{\prime\,2}}{16\pi}\biggl[\ln\frac{T'}{m_E'}+\frac32+2\ln2-\frac{35\zeta(3)}{2\pi^2}\biggr]+O(g^3T^3).
 \label{eq:sigma}
\end{equation}

The difference in free energy per unit area, $V_{\rm plane}(P_{\rm c})-V_{\rm plane}(P_{\rm d})=-4\sigma$, is
\begin{equation}
 \frac{V_{\rm plane}(P_{\rm c})-V_{\rm plane}(P_{\rm d})}{T^3}
 =-\frac{g^2}{24\pi}\biggl(\ln\frac1g+c\biggr)+O(g^3),
 \label{eq:main}
\end{equation}
with $c\coloneqq\tfrac32+\ln(2\sqrt6)-35\zeta(3)/(2\pi^2)$.
The logarithm alone fixes the sign only for $g\to0$.
Since $c>0$, the expression in parentheses is positive for all $g\leqslant1$.
Debye screening thus selects the confined phase at weak coupling.
The two phases differ in the renormalized Polyakov loop on the plane~\cite{Polyakov80,Kaczmarek} (End~Matter).

\prlsec{Polyakov loop potential}
Between the minima, the potential depends on what is held fixed.
At order $g^2$, the expectation value of the Polyakov loop deviates from its value for the background field.
As in the conventional theory~\cite{Belyaev,KA,DGKA}, we define the potential as a function of the Polyakov loop: we fix the spatial average of the normalized trace of the Wilson line of Fig.~\ref{fig:geometry}(b) at its value for a uniform background, $\tfrac12\tr P^2=\cos\phi$.
For $0\leqslant\phi\leqslant\pi$, we find
\begin{equation}
 V_{\rm plane}(\phi)=\frac{Tm_E^{\prime\,2}}{16\pi}\bigl[f_0(\phi)+f_1(\phi)-w(\phi)J(\phi)\bigr].
 \label{eq:em-closed}
\end{equation}

The terms $f_0$ and $f_1$ are the graphs of Eq.~\eqref{eq:insert} at a fixed background field, with the Debye mass resummed: in $f_0$, the line with $\mathsf S$ is neutral ($h=0$); in $f_1$, it is charged ($h=\pm1$).
The term $-wJ$ converts the fixed background field into a fixed Polyakov loop: $w(\phi)$ is the slope of Eq.~\eqref{eq:cover}, and $J(\phi)$ is the shift of the Polyakov loop caused by the exchange of a gluon between the Wilson line and its mirror image.
End~Matter gives their explicit forms [Eqs.~\eqref{eq:em-F0}, \eqref{eq:em-Fpm}, and \eqref{eq:em-constraint}].
\begin{figure}[t]
 \centering
 \includegraphics[width=\columnwidth]{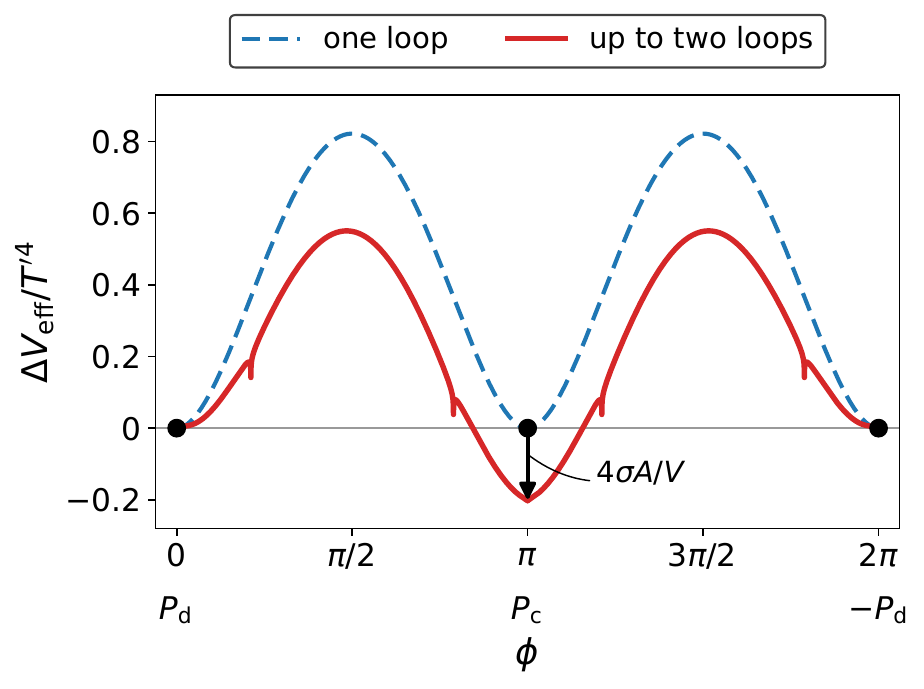}
 \caption{Polyakov loop potential [Eq.~\eqref{eq:split}] for $g=1$ and $A/V=T$ in units of $T'^4$. The solid curve includes the one-loop term and drops by $4\sigma A/V$ at $P_{\rm c}$ (arrow). The narrow dips lie outside the range of validity~\cite{SM}.}
 \label{fig:pot}
\end{figure}
At $\phi=0$ and $\pi$, $J$ vanishes and $(Tm_E^{\prime\,2}/16\pi)(f_0+f_1)$ reduces to $3\sigma$ and $-\sigma$, so that Eq.~\eqref{eq:em-closed} reproduces Eq.~\eqref{eq:tradj}.

Adding the rescaled volume term gives (Fig.~\ref{fig:pot})
\begin{equation}
 V_{\rm eff}\coloneqq\frac{F_R}V=\biggl(1-\frac{5g^2}{8\pi^2}\biggr)V_{\rm eff}^{(1)}+\frac AV\,V_{\rm plane}+O(g^3).
 \label{eq:split}
\end{equation}
Between $P_{\rm d}$ and $P_{\rm c}$, the one-loop curve is symmetric about $\phi=\pi/2$.
Under $\phi\to\pi-\phi$, $f_0$ is invariant and $f_1$ changes sign, and $wJ$ consists of an invariant term from the neutral component and a sign-changing term from the charged components (End~Matter).
Only the charged components break the symmetry of the curve at two loops.
Since the volume term is the same in both phases, the free energy difference comes entirely from the area term and grows with the area.
A term absent from the bulk free energy density determines the phase on the plane.

\prlsec{Static quarks on the reflection plane}
We now show that the selected phase confines quarks on the plane.
The free energy of a static quark-antiquark pair at separation $r$ on the plane is $F_{Q\bar Q}(r)=-T\ln\expval{L(r)L(0)}$~\cite{McLerranSvetitsky}.
At $P_{\rm c}$, $\expval{L}=0$ on the plane to all orders (End~Matter): the correlator has no constant term, and $F_{Q\bar Q}$ is fixed by how it decays.
Near $P_{\rm c}$, the loop on the plane is linear in the static neutral component of $a_\tau$: $L=-(g/2T)a_\tau^3+\cdots$.
Debye screening gives this component the mass $m_E'$, so that (End~Matter)
\begin{equation}
 \expval{L(r)L(0)}\simeq\frac{g^2\mathrm e^{-m_E'r}}{16\pi Tr},\qquad
 F_{Q\bar Q}(r)\simeq Tm_E'r,
 \label{eq:pair}
\end{equation}
for $1/m_E'\ll r\ll1/(g^2T)$.
In the QGP, Debye screening makes the pair free energy saturate.
Here, the same exponential decay makes it rise linearly: each further Debye length $1/m_E'$ costs a free energy $T$.
The string tension $Tm_E'=gT^2/\sqrt6$ grows with temperature.

Debye screening thus acts twice.
Through the charged components of the static $a_\tau$, it selects the confined phase [Eq.~\eqref{eq:tradj}].
Through the neutral component, it confines the pair: the Debye mass of this component determines the force.
This confinement is restricted to the plane: away from it, the Wilson line is $P^2$ [Fig.~\ref{fig:geometry}(b)], with nonzero trace at $P_{\rm c}$.

\begin{figure}[t]
 \centering
 \includegraphics[width=\columnwidth]{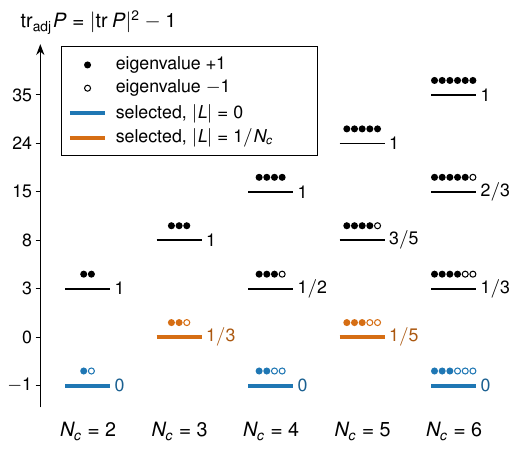}
 \caption{One-loop minima for $N_c=2,\ldots,6$, ordered by $V_{\rm plane}/\sigma=\tr_{\rm adj}P$. Dots show the eigenvalues of $P$ up to a common phase: filled, $+1$; open, $-1$. Labels give $\abs{L}$. Thick lines mark the backgrounds selected at weak coupling.}
 \label{fig:levels}
\end{figure}

\prlsec{General $N_c$}
The result extends to any number of colors $N_c$.
At each one-loop minimum, $P^2$ is a center element $z\bm1$ (End~Matter).
Each eigenvalue of $P$ is then a square root of $z$: up to a common phase, the eigenvalues are $\pm1$.
At these minima, adjoint fields do not feel the background on the double cover, so $\sigma$ is the same integral, Eq.~\eqref{eq:sigma} with $m_E^{\prime\,2}=g^2N_cT'^2/3$, and only the signs remain to be counted.
The area term is again $V_{\rm plane}=\sigma\tr_{\rm adj}P=\sigma(\abs{\tr P}^2-1)$ with $\sigma>0$.
It is lowest when $\abs{\tr P}$ is smallest, that is, when the numbers of the two signs are as equal as possible (Fig.~\ref{fig:levels}).

The reason is the same as for two colors.
A static electric component that connects eigenvalues of opposite signs is odd under the reflection and lowers the free energy.
For even $N_c$, the eigenvalues cancel in pairs, and $L\coloneqq\tr P/N_c=0$.
For odd $N_c$, one eigenvalue is left over, so that $\abs{L}=1/N_c$.
The selected backgrounds (thick lines in Fig.~\ref{fig:levels}) therefore have
\begin{equation}
 \abs{L}_{\rm min}=
 \begin{cases}
  0&(N_c\colon\text{even}),\\
  1/N_c&(N_c\colon\text{odd}).
 \end{cases}
 \label{eq:evenodd}
\end{equation}
For even $N_c$, the center transformation $P\mapsto-P$ exchanges the two sets of eigenvalues, so that a $\mathbb Z_2$ center symmetry is not spontaneously broken.
For odd $N_c$, no one-loop minimum has $L=0$: center symmetry is completely and spontaneously broken on the plane, and the pair free energy saturates even there.

\prlsec{Outlook}
At $r\sim1/(g^2T)$, magnetic fluctuations become nonperturbative~\cite{Linde,GPY}.
Determining the slope of the pair free energy there and the order-$g^3$ correction to the area term calls for an effective theory of the static modes~\cite{BraatenNieto,Kajantie} with the reflection plane as a defect.

Lattice simulations with the boundary condition~\eqref{eq:gauge} can test our predictions.
First, in the distribution of the Polyakov loop on the plane, the logarithm of the probability ratio of $P_{\rm c}$ to $P_{\rm d}$ should grow as $4\sigma A/T$, with $A$ the total area of the planes.
Second, for three and four colors, this distribution should reveal the even-odd effect of Eq.~\eqref{eq:evenodd}.
Third, for $1/m_E'\ll r\ll1/(g^2T)$, the pair free energy on the plane should have the slope $Tm_E'$ to leading order.
With $m_E'$ measured in conventional $SU(2)$ Yang-Mills theory at $T'$~\cite{ArnoldYaffe}, this test has no adjustable parameter.
\begin{acknowledgments}
The author thanks Kenji Fukushima, Yui Hayashi, and Yuya Tanizaki for fruitful discussions.
\end{acknowledgments}

\bibliography{manuscript_YM}

\onecolumngrid
\begin{center}\textbf{End Matter}\end{center}
\twocolumngrid

\prlsec{Graphs with $\mathsf S$}
In the background-field Feynman gauge, the quadratic actions of the gluon and the ghost both involve $-\bar D^2$, so that they share the propagator $G=(-\bar D^2)^{-1}$ on the double cover.
For fields that obey the boundary conditions, the action equals half the conventional action integrated over the double cover.
The propagators are therefore twice $G$ times the projectors, $(1+R_z\mathsf S)G$ and $(1+\mathsf S)G$ [Eq.~\eqref{eq:prop}], and each vertex is integrated over the double cover with a factor $\tfrac12$.

In a graph with two three-point vertices $x$ and $y$, we change variables as $y\to\mathsf Sy$, which maps the double cover onto itself.
The vertex keeps its form because the action is invariant under $a_\mu(x)\to{(R_z)_\mu}^\nu a_\nu(\mathsf Sx)$ and $c(x)\to c(\mathsf Sx)$, and each of the three lines at $y$ gains or loses $\mathsf S$ because $G(x,\mathsf S^2y)=G(x,y)$.
Graphs with two $\mathsf S$ therefore equal graphs with one, and graphs with three equal graphs with none [Fig.~\ref{fig:graphs}(a)].
The vertex factors $(\tfrac12)^2$ and the factor 2 from the graphs with two $\mathsf S$ give the coefficient of Eq.~\eqref{eq:insert}~\cite{SM}.

Since $R_z$ reverses only the $z$ component, $\tr(R_z\varPi)=\varPi_{\mu\mu}-2\varPi_{zz}$.
With $K$ the momentum of the line with $\mathsf S$ [Eq.~\eqref{eq:em-sigma}], and $Q$ the loop momentum, the terms of the one-loop integrands with $1/Q^2$ or $1/(Q+K)^2$ alone cancel among the three graphs of $\tr(R_z\varPi)$, and those with $K^2/[Q^2(Q+K)^2]$ cancel between $\tr(R_z\varPi)$ and $2\varSigma$.
Only the $p_z^2$ term from $-2\varPi_{zz}$ survives, which gives Eq.~\eqref{eq:em-B}.

\prlsec{Evaluation of $\sigma$}
We write $B=B_{\rm th}+B_{\rm vac}$, where $B_{\rm vac}$ is the part that remains for $T'\to0$ at fixed $K$.
The sum over $m$ in Eq.~\eqref{eq:em-B} gives the Bose-Einstein distribution $n_{\rm B}(p)=1/(\mathrm e^{p/T'}-1)$:
\begin{equation}
 B_{\rm th}(K)=32g^2\!\int\!\frac{\dd^3p}{(2\pi)^3}\;\frac{p_z^2n_{\rm B}(p)}{p}
 \mathrm{Re}\frac1{K^2+2\bm p\cdot\bm k+2\mathrm i\omega_np},
 \label{eq:em-Bth}
\end{equation}
where $\omega_n=2\pi nT'$.
At $n=0$, the denominator vanishes within the range of integration, and the real part means the principal value.
The angular integral $\text{p.v.}\!\int\!\dd\Omega\;\hat p_z^2/(k^2+2\bm p\cdot\bm k_\parallel)=(\pi/p^2)\,h(k/2p)$ with $k\coloneqq\norm{\bm k_\parallel}$ then gives
\begin{align}
 B_{\rm th}(0,\bm k_\parallel)&=\frac{4g^2}{\pi^2}\int_0^\infty\!\dd p\;p\,n_{\rm B}(p)\,h\biggl(\frac k{2p}\biggr),\notag\\
 h(s)&\coloneqq\frac12+\frac{1-s^2}{4s}\ln\abs{\frac{1+s}{1-s}}.
 \label{eq:Bstatic}
\end{align}
Since $h(0)=1$, we find $B_{\rm th}(0,\bm k_\parallel\to0)=m_E^{\prime\,2}$: the static electric field acquires the Debye mass.

At $n=0$, the expansion in $\varPi$ that led to Eq.~\eqref{eq:insert} fails for $k\lesssim m_E'$, where $B_{\rm th}(0,\bm k_\parallel\to0)=m_E^{\prime\,2}$ is not small compared with $k^2$: the $n=0$ term of Eq.~\eqref{eq:em-sigma}, $\tfrac T8\int\dd^2k_\parallel/(2\pi)^2\;B(0,\bm k_\parallel)/k^2$, diverges logarithmically as $k\to0$.
Since $m_E^{\prime\,2}$ comes from the self-energy $\varPi_{\tau\tau}$ of $a_\tau$, we keep $\ln(k^2+m_E^{\prime\,2})-\ln k^2=\ln(1+m_E^{\prime\,2}/k^2)$ unexpanded for $a_\tau$ at $n=0$ and leave the remainder $B_{\rm th}(0,\bm k_\parallel)-m_E^{\prime\,2}$ at first order.
For $n\neq0$, $K^2\geqslant(2\pi T')^2$ and the expansion holds.
We thus find
\begin{align}
 \sigma&=\frac T8\!\int\!\frac{\dd^2k_\parallel}{(2\pi)^2}\biggl[\ln\biggl(1+\frac{m_E^{\prime\,2}}{\bm k_\parallel^2}\biggr)+\frac{B_{\rm th}(0,\bm k_\parallel)-m_E^{\prime\,2}}{\bm k_\parallel^2}\biggr]\notag\\
 &\quad+\frac T8\sum_{n\neq0}(-1)^n\!\int\!\frac{\dd^2k_\parallel}{(2\pi)^2}\;\frac{B_{\rm th}(K)}{K^2}\notag\\
 &\quad+\frac T8\sum_{n\in\mathbb Z}(-1)^n\!\int\!\frac{\dd^2k_\parallel}{(2\pi)^2}\;\frac{B_{\rm vac}(K)}{K^2}.
 \label{eq:em-split}
\end{align}
The three lines are $\sigma_{\rm s}$, $\sigma_{\rm ns}$, and $\sigma_{\rm vac}$, in this order.
In $\sigma_{\rm s}$, we integrate the two terms up to a common cutoff $k=\varLambda$.
In units of $Tm_E^{\prime\,2}/16\pi$, the first term gives $\ln(\varLambda/m_E')+\tfrac12$.
The second term, integrated over $k$ before $p$ with $h(s)+h(1/s)=1$, gives $\ln(T'/\varLambda)+(6/\pi^2)\int_0^\infty\dd x\;x\ln2x/(\mathrm e^x-1)$.
The cutoff cancels, and we find
\begin{equation}
 \sigma_{\rm s}=\frac{Tm_E^{\prime\,2}}{16\pi}\biggl[\ln\frac{T'}{m_E'}+\frac32+\ln2-\gamma_{\rm E}+\frac{6\zeta'(2)}{\pi^2}\biggr].
 \label{eq:sig-s}
\end{equation}
In $\sigma_{\rm ns}$, integrating over $\bm k_\parallel$ before $p$ and using $\sum_{n\neq0}(-1)^n/(4\pi^2n^2+v^2)=1/[2v\sinh(v/2)]-1/v^2$ for the sum over $n$, we find~\cite{SM}
\begin{equation}
 \sigma_{\rm ns}=\frac{Tm_E^{\prime\,2}}{16\pi}\biggl[\gamma_{\rm E}+\ln2-\frac{6\zeta'(2)}{\pi^2}-\frac{63\zeta(3)}{4\pi^2}\biggr].
 \label{eq:sig-ns}
\end{equation}
In $\sigma_{\rm vac}$, dimensional regularization gives
\begin{equation}
 B_{\rm vac}(K)=\frac{g^2K^2}{12\pi^2}\biggl(\ln\frac{K^2}{\mu^2}+C\biggr).
 \label{eq:vac}
\end{equation}
The constant $C$ contains the ultraviolet divergence, but it drops out of the alternating sum over $n$.
This is why no coupling renormalization is needed at this order.
With $\sum_{n\in\mathbb Z}(-1)^n\ln(\omega_n^2+k^2)=2\ln\tanh(k/2T)$ and $\int_0^\infty\!\dd u\;u\ln\tanh u=-\tfrac7{16}\zeta(3)$, the logarithm gives
\begin{equation}
 \sigma_{\rm vac}=-\frac{Tm_E^{\prime\,2}}{16\pi}\,\frac{7\zeta(3)}{4\pi^2}.
 \label{eq:sig-vac}
\end{equation}

\prlsec{Renormalized Polyakov loop}
At $P_{\rm c}$, the center transformation followed by the global gauge transformation that exchanges the two eigenvalues of $P_{\rm c}$ preserves the background and reverses $L$, so that $\expval{L}=0$ to all orders.
At $P_{\rm d}$, the Polyakov loop requires renormalization~\cite{Polyakov80,Kaczmarek}: the correction of order $g^2$ to $\expval{L}$ is $-\beta\,\delta m$, where $\delta m$ is the linearly divergent self-energy of a static color source.
It vanishes in dimensional regularization, so that $\expval{L}=1+O(g^3)$.

\prlsec{Polyakov loop correlator on the reflection plane}
Adding the $\tau$-independent part of $a_\tau^3$ to the background $P_{\rm c}$ shifts $\phi\to\pi+ga_\tau^3/T$, so that $L=\cos(\phi/2)$ on the plane becomes $L=-(g/2T)a_\tau^3+\cdots$.
At $P_{\rm c}$, the static charged components obey $a(-z)=-a(z)$ and vanish on the plane $z=0$, whereas the neutral component obeys $a_\tau^3(-z)=a_\tau^3(z)$ and does not.
Its Debye-screened propagator~\cite{Nadkarni}, $\expval{a_\tau^3(\bm r)a_\tau^3(0)}=T\mathrm e^{-m_E'r}/(4\pi r)$, gives Eq.~\eqref{eq:pair}, with $F_{Q\bar Q}(r)\simeq Tm_E'r+T\ln(16\pi Tr/g^2)$ for $1/T\ll r\ll1/(g^2T)$.

\prlsec{Area term between the minima}
For $\pi<\phi<2\pi$, the invariance under $\phi\to-\phi$ (Weyl reflection) and $\phi\to\phi+2\pi$ (center transformation) gives $V_{\rm plane}(2\pi-\phi)=V_{\rm plane}(\phi)$.
For $0<\phi<\pi$, two things change in Eq.~\eqref{eq:insert} relative to the minima.
For $h=\pm1$, $h\phi/\pi$ is not an integer, so the relabeling of $n$ that led to Eq.~\eqref{eq:tradj} cannot remove the background; we retain the frequencies $(\pi n-h\phi)T$ on the line with $\mathsf S$ and in the self-energies.
Moreover, the squared Debye mass of the neutral component becomes $\lambda(\phi)m_E^{\prime\,2}$, where $\lambda(\phi)\coloneqq(6/T^4)\,\partial_\phi^2V_{\rm eff}^{(1)}=1-6\phi/\pi+6\phi^2/\pi^2$ is the curvature of Eq.~\eqref{eq:cover}.

In $f_0$, the line with $\mathsf S$ is neutral ($h=0$); both internal lines of the self-energy are then charged, with frequencies shifted by $\pm\phi T$.
In $f_1$, the sum of two graphs, the line with $\mathsf S$ is charged ($h=\pm1$); one internal line is then charged and the other neutral.
In both, we resum the Debye mass as in Eq.~\eqref{eq:em-split}.
Written as sums over the winding number $k$ around the imaginary-time direction, the Matsubara sums contain the background only through the phase $\mathrm e^{\mathrm ik\phi}$ of a charged component and give the Clausen functions $\Cl_2(x)=\sum_{k\geqslant1}\sin(kx)/k^2$ and $\Cl_3(x)=\sum_{k\geqslant1}\cos(kx)/k^3$.
We find~\cite{SM}
\begin{align}
 f_0&=\lambda(\phi)\biggl[\ln\frac{T'}{m_E'}-\frac12\ln\abs{\lambda(\phi)}+\frac32+2\ln2\biggr]-\frac{7\zeta(3)}{\pi^2}\notag\\
 &\quad+\frac6{\pi^2}\biggl\{\biggl(\frac\pi2-\phi\biggr)\bigl[\Cl_2(2\phi)+\Cl_2(\pi-2\phi)\bigr]\notag\\
 &\qquad\qquad-\Cl_3(2\phi)+\Cl_3(\pi-2\phi)\biggr\},
 \label{eq:em-F0}
\end{align}
and
\begin{align}
 f_1&=2w(\phi)-[1+\lambda(\phi)]\ln\tan\frac\phi2\notag\\
 &\quad+\frac{12}{\pi^2}\biggl(\frac\pi2-\phi\biggr)\bigl[\Cl_2(\phi)+\Cl_2(\pi-\phi)\bigr]\notag\\
 &\quad-\frac{20}{\pi^2}\bigl[\Cl_3(\phi)-\Cl_3(\pi-\phi)\bigr]+2\rho(x_1)-2\rho(x_2).
 \label{eq:em-Fpm}
\end{align}
Here $w(\phi)\coloneqq-(6/T^4)\,\dd V_{\rm eff}^{(1)}/\dd(\cos\phi)=\phi(\pi-\phi)(\pi-2\phi)/(\pi^2\sin\phi)$ is the slope of Eq.~\eqref{eq:cover}, $\rho(x)\coloneqq\tfrac12-\tfrac12(1+x)\ln(1+1/x)$, $x_1=(24/g^2)\tan^2(\phi/2)$, and $x_2=(24/g^2)\cot^2(\phi/2)$.
The function $\rho$ is the Debye correction that cancels the divergence of $\ln\tan(\phi/2)$ at the minima~\cite{SM}.

\prlsec{Holding the Polyakov loop fixed}
Expanding the Wilson line in Fig.~\ref{fig:geometry}(b) to second order in $a_\tau$ gives a contraction within the line, included in the volume term of Eq.~\eqref{eq:split}~\cite{KA,DGKA}, and a gluon exchange between the line and its mirror image, which shifts the spatial average by a term proportional to $A/V$.
The part of this shift that diverges logarithmically near the plane is a constant plus a multiple of $\cos\phi$.
We absorb it in the normalization of the loop, which we fix by requiring that $P^2=\pm\bm1$ correspond to $\phi=0$ and $\pi$.
The remaining shift is $-g^2AJ/(16\pi TV)$ with
\begin{align}
 J&=J_{\rm c}-\frac{\cos\phi}2\ln\abs{\lambda(\phi)}\notag\\
 &\quad-\ln\biggl[\biggl(1+\frac{g^2}{24}\cot^2\frac\phi2\biggr)\biggl(1+\frac{g^2}{24}\tan^2\frac\phi2\biggr)\biggr],\notag\\
 J_{\rm c}&\coloneqq\sin\phi\sum_{n\in\mathbb Z}\frac{(-1)^n}{\pi n+\phi}\,\ln\frac{m_E^{\prime\,2}}{(\pi n+\phi)^2T^2}.
 \label{eq:em-constraint}
\end{align}
To keep the spatial average at $\cos\phi$, we shift $\cos\phi$ of the background by the opposite amount, which changes the volume term $V\,V_{\rm eff}^{(1)}$ by $[\dd V_{\rm eff}^{(1)}/\dd(\cos\phi)]\,g^2J/(16\pi T)=-(Tm_E^{\prime\,2}/16\pi)\,wJ$ per unit area, the last term of Eq.~\eqref{eq:em-closed}.

The term $J_{\rm c}$ is the exchange of charged gluons, and the other two terms account for the Debye screening of the neutral component and of the charged modes~\cite{SM}.
Under $\phi\to\pi-\phi$, $w$ and $\cos\phi$ change sign, while $J_{\rm c}$, $\lambda(\phi)$, and the last term of Eq.~\eqref{eq:em-constraint} are invariant.
In $wJ$, the term with $\ln\abs{\lambda(\phi)}$ is therefore invariant and the rest changes sign.

\prlsec{One-loop minima for general $N_c$}
For $SU(N_c)$, $P^2$ at a one-loop minimum is a center element $\mathrm e^{2\pi\mathrm ij/N_c}\bm1$ with $j\in\mathbb Z$, so that each eigenvalue of $P$ is $\pm\mathrm e^{\mathrm i\pi j/N_c}$.
With $k$ the number of eigenvalues with the minus sign, a gauge transformation brings $P$ to $\mathrm e^{\mathrm i\pi j/N_c}\diag(\bm1_{N_c-k},-\bm1_k)$.
Since $P\in SU(N_c)$, $\det P=\mathrm e^{\mathrm i\pi j}(-1)^k=(-1)^{j+k}=1$, and $j+k$ is even.
Counting the signs of the $N_c^2-1$ color components gives $\tr_{\rm adj}P=\abs{\tr P}^2-1=(N_c-2k)^2-1$, so that Eq.~\eqref{eq:tradj} holds for all $N_c$~\cite{SM}.
Since $B(K)$ and $m_E^{\prime\,2}$ are both proportional to $g^2N_c$, $\sigma$ is given by Eq.~\eqref{eq:sigma} with $m_E^{\prime\,2}=N_cg^2T'^2/3$.
The same skewed $SU(3)$ and partially confined $SU(4)$ backgrounds arise when an adjoint Polyakov loop term is added to the action~\cite{MyersOgilvie,Pisarski00,MMO}; here gluon interactions generate it, with a calculable coefficient $\sigma$.
\clearpage
\onecolumngrid
\begin{center}\textbf{\large Supplemental Material}\end{center}
\twocolumngrid
\setcounter{equation}{0}
\renewcommand{\theequation}{S\arabic{equation}}
\makeatletter\@ifundefined{theHequation}{}{\renewcommand{\theHequation}{S\arabic{equation}}}\makeatother
\setlength{\abovedisplayskip}{6pt plus 2pt minus 2pt}\setlength{\belowdisplayskip}{6pt plus 2pt minus 2pt}
\makeatletter\def\section{\@startsection{section}{1}{\z@}{0.45cm \@plus1ex \@minus.2ex}{0.25cm}{\normalfont\small\bfseries\centering}}\makeatother
Equation numbers without the prefix S refer to the Letter.
We use the notation of the Letter: $T'=T/2$, $m_E^{\prime\,2}=2g^2T'^2/3$, and $n_{\rm B}(p)=1/(\mathrm e^{p/T'}-1)$.

\section{One-loop Polyakov loop potential from the mode sum}

We derive Eq.~(5) in the same way as the GPY-W potential~\cite{GPY,Weiss}.
Since the area term vanishes, Eq.~(4) gives $V_{\rm eff}^{(1)}=(T'/V)\Tr_{2\beta}\ln(-\bar D^2)$.
The trace runs over the modes $E_h\mathrm e^{\mathrm i\pi nT\tau+\mathrm i\bm k\cdot\bm x}$ of period $2\beta$, where the color matrix $E_h$ has charge $h=0,\pm1$, $[\sigma^3/2,E_h]=hE_h$.
The eigenvalue of $-\bar D^2$ is $(\pi n-h\phi)^2T^2+\bm k^2=T'^2(2\pi n-2h\phi)^2+\bm k^2$: the background shifts the Matsubara frequency $2\pi nT'$ by $2h\phi T'$.
Counting the plane waves by $V\int\dd^3k/(2\pi)^3$, we have
\begin{equation}
 V_{\rm eff}^{(1)}=\sum_{h=0,\pm1}\int\!\frac{\dd^3k}{(2\pi)^3}\;T'\sum_{n\in\mathbb Z}\ln\bigl[T'^2(2\pi n-2h\phi)^2+\bm k^2\bigr].
 \label{eq:sm-modesum}
\end{equation}
With $k=\norm{\bm k}$ and $\alpha=2h\phi$, the Matsubara sum is
\begin{align}
 &T'\sum_{n\in\mathbb Z}\ln\bigl[T'^2(2\pi n-\alpha)^2+k^2\bigr]\notag\\
 &=k+T'\ln\bigl(1-\mathrm e^{-k/T'-\mathrm i\alpha}\bigr)+T'\ln\bigl(1-\mathrm e^{-k/T'+\mathrm i\alpha}\bigr)+C,
 \label{eq:sm-matsubara}
\end{align}
which follows from $\sum_{n\in\mathbb Z}(w-2\pi\mathrm in)^{-1}=\tfrac12\coth(w/2)$ after differentiation with respect to $k$.
The zero-point energy $k$ and the constant $C$ do not depend on the background, and we drop them.
Expanding the logarithms by $\ln(1-z)=-\sum_{j\geqslant1}z^j/j$ and using $\int\dd^3k\;\mathrm e^{-jk/T'}/(2\pi)^3=T'^3/(\pi^2j^3)$, we obtain
\begin{align}
 V_{\rm eff}^{(1)}&=-\frac{2T'^4}{\pi^2}\sum_{j=1}^\infty\frac{1+2\cos(2j\phi)}{j^4}\notag\\
 &=-\frac{2T'^4}{\pi^2}\sum_{j=1}^\infty\frac{\tr_{\rm adj}(P^{2j})}{j^4}.
 \label{eq:sm-winding}
\end{align}
Before the momentum integral, the $j$th term contains the Boltzmann factor $\mathrm e^{-2j\beta k}$ and the adjoint trace of the Wilson line that winds $j$ times around the double cover.
The Fourier series $\sum_{j\geqslant1}\cos(2\pi jx)/j^4=-(\pi^4/3)B_4(x)$ for $0\leqslant x\leqslant1$ then gives Eq.~(5).

\section{Coefficients of the two-loop area term}

The coefficients in Fig.~3(c) of the Letter follow from Wick contraction.
On the left-hand side, each coefficient is the number of ways to place one $\mathsf S$ on a line: from left to right, 2 for either of the two loops, 3 for any of the three lines, 1 for the single gluon line, and 2 for either of the two ghost lines.
On the right-hand side, $\tfrac12$ and $-1$ are the coefficients of the one-loop free energy, $\tfrac12\Tr\ln$ for gluons and $-\Tr\ln$ for ghosts.

When the fields are extended to the double cover by the boundary conditions, the Lagrangian density takes the same value at a point and at its mirror point, so that the action is half the integral of the conventional Lagrangian density over the double cover.
Each vertex therefore carries a factor $\tfrac12$ and is integrated over the double cover.
Moreover, the graphs with two $\mathsf S$ equal those with one [Fig.~3(a) of the Letter].
For the graphs with two three-point vertices, the factor is $(\tfrac12)^2\cdot2=\tfrac12$.
The graph with a four-point vertex has no partner with two $\mathsf S$, and the factor is $\tfrac12$ as well.
The area term therefore contributes $\tfrac12\cdot\tfrac12\Tr_{2\beta}\{\mathsf S[\tr(R_z\varPi)-2\varSigma]/(-\bar D^2)\}$ to $-\ln Z_R$, which is Eq.~(7).

The four-point vertex is proportional to the square of a commutator, $\tr([a_\mu,a_\nu]^2)$, and is antisymmetric under the exchange of two gluons.
When both lines return to the same vertex, the term in which the vector indices close within each line and the term in which they close between the two lines appear with opposite signs.
By Eq.~(6), a line without $\mathsf S$ carries $\delta_{\mu\nu}$ in the vector indices, and a line with $\mathsf S$ carries $(R_z)_{\mu\nu}$.
When both lines carry $\mathsf S$, the two terms give $(\tr R_z)^2=4$ and $\tr R_z^2=4$, whose difference vanishes, so that the graph vanishes.
This is why it has no partner with two $\mathsf S$.

The factor $A/2$ in Eq.~(8) then gives $T\cdot\tfrac14\cdot\tfrac12=T/8$ per unit area in Eq.~(10).

\section{The three parts of $\sigma$}

\textit{First line of Eq.~(20).}---For $K_\tau=0$ and $\bm k=(\bm k_\parallel,0)$, the angular integral in Eq.~(18) is
\begin{align}
 \text{p.v.}\!\int\!\dd\Omega\;\frac{\hat p_z^2}{\bm k_\parallel^2+2\bm p\cdot\bm k_\parallel}
 &=\frac\pi{2pk}\,\text{p.v.}\!\int_{-1}^{1}\!\dd u\;\frac{1-u^2}{u+s}\notag\\
 &=\frac{\pi}{p^2}\,h(s),
\end{align}
where $k=\norm{\bm k_\parallel}$, $s=k/2p$, p.v.\ denotes the Cauchy principal value, and
\begin{equation}
 h(s)=\frac12+\frac{1-s^2}{4s}\ln\abs{\frac{1+s}{1-s}}.
\end{equation}
Equation~(18) then becomes
\begin{equation}
 B_{\rm th}(0,\bm k_\parallel)=\frac{4g^2}{\pi^2}\int_0^\infty\!\dd p\;p\,n_{\rm B}(p)\,h\biggl(\frac k{2p}\biggr).
 \label{eq:Bth-static}
\end{equation}
Since $h(0)=1$ and $\int_0^\infty\dd p\;p\,n_{\rm B}(p)=\pi^2T'^2/6$, the limit $k\to0$ reproduces $B(0,\bm k_\parallel\to0)=m_E^{\prime\,2}$.

The function $h$ satisfies $h(s)+h(1/s)=1$.
Changing the variable $s\to1/s$ for $s>1$ therefore gives
\begin{equation}
 \int_0^\infty\frac{\dd s}s\,\bigl[h(s)-\Theta(1-s)\bigr]=0,
\end{equation}
so that
\begin{equation}
 \int_0^\varLambda\frac{\dd k}k\,\biggl[h\biggl(\frac k{2p}\biggr)-1\biggr]=\ln\frac{2p}\varLambda+o(1)
\end{equation}
for $\varLambda\to\infty$.
With Eq.~\eqref{eq:Bth-static}, the second term in the first line of Eq.~(20), integrated up to $k=\varLambda$, is
\begin{equation}
 \frac{Tm_E^{\prime\,2}}{16\pi}\,\frac6{\pi^2T'^2}\int_0^\infty\!\dd p\;p\,n_{\rm B}(p)\ln\frac{2p}\varLambda.
\end{equation}
The moment follows from $\int_0^\infty\dd p\;p^{u-1}n_{\rm B}(p)=T'^u\varGamma(u)\zeta(u)$ by differentiating at $u=2$:
\begin{equation}
 \frac6{\pi^2T'^2}\int_0^\infty\!\dd p\;p\,n_{\rm B}(p)\ln\frac p{T'}=1-\gamma_{\rm E}+\frac{6\zeta'(2)}{\pi^2}.
\end{equation}
The first term in the first line of Eq.~(20) gives
\begin{equation}
 \frac T8\int_0^\varLambda\frac{k\,\dd k}{2\pi}\,\ln\biggl(1+\frac{m_E^{\prime\,2}}{k^2}\biggr)
 =\frac{Tm_E^{\prime\,2}}{16\pi}\biggl(\ln\frac\varLambda{m_E'}+\frac12\biggr)
\end{equation}
up to terms of order $m_E^{\prime\,2}/\varLambda^2$.
The cutoff cancels in the sum, and the first line contributes
\begin{equation}
 \frac32+\ln2-\gamma_{\rm E}+\frac{6\zeta'(2)}{\pi^2}
 \label{eq:c-static}
\end{equation}
which, together with $\ln(T'/m_E')$, is the bracket of $\sigma_{\rm s}$ in Eq.~(21).

\textit{Second line.}---In this paragraph, we set $T'=1$ and write $\omega_n=2\pi n$ and $a=\abs{p_z}$.
For $n\neq0$, we combine the denominators $K^2$ and $K^2+2\bm p\cdot\bm k+2\mathrm i\omega_np$ with a Feynman parameter $x$ and integrate over $\bm k_\parallel$:
\begin{align}
 &\mathrm{Re}\int\!\frac{\dd^2k_\parallel}{(2\pi)^2}\,\frac1{K^2\,(K^2+2\bm p\cdot\bm k+2\mathrm i\omega_np)}\notag\\
 &\quad=\frac1{4\pi}\,\mathrm{Re}\int_0^1\!\frac{\dd x}{(\omega_n+\mathrm ixp)^2+x^2a^2}\notag\\
 &\quad=\frac1{8\pi a}\int_{p-a}^{p+a}\!\frac{\dd v}{\omega_n^2+v^2}.
\end{align}
The sum over $n$ follows from
\begin{equation}
 \sum_{n\neq0}\frac{(-1)^n}{\omega_n^2+v^2}=\frac1{2v\sinh(v/2)}-\frac1{v^2}.
\end{equation}
For fixed $p$, the region $0<a<p$, $p-a<v<p+a$ is the region $0<v<2p$, $\abs{p-v}<a<p$.
Integrating over $a$ and writing $v=2w$, we find that the second line of Eq.~(20), in units of $Tm_E^{\prime\,2}/16\pi$, is
\begin{equation}
 \frac6{\pi^2}\int_0^\infty\!\dd p\;n_{\rm B}(p)\int_0^p\!\dd w\;(p-w)\biggl(\frac1{\sinh w}-\frac1w\biggr).
\end{equation}
The expression in parentheses is the derivative of $\ln[(2/w)\tanh(w/2)]$.
Integrating by parts in $w$ and using $\int_w^\infty\dd p\;n_{\rm B}(p)=-\ln(1-\mathrm e^{-w})$, we obtain
\begin{align}
 &-\frac6{\pi^2}\int_0^\infty\!\dd w\;\ln\bigl(1-\mathrm e^{-w}\bigr)\ln\biggl(\frac2w\tanh\frac w2\biggr)\notag\\
 &\qquad=\gamma_{\rm E}+\ln2-\frac{6\zeta'(2)}{\pi^2}-\frac{63\zeta(3)}{4\pi^2},
 \label{eq:c-nonstatic}
\end{align}
which is the bracket of $\sigma_{\rm ns}$ in Eq.~(22).
To evaluate the integral, we integrate the moment of $\ln(2p)$ in the first line by parts in the same way.
In the sum of the two thermal terms, the logarithms of $w$ cancel, and the remaining integrals follow from $\int_0^1(\dd u/u)\ln^2(1-u)=2\zeta(3)$ and $\int_0^1(\dd u/u)\ln(1-u)\ln(1+u)=-\tfrac58\zeta(3)$ with $u=\mathrm e^{-w}$.
The sum of Eqs.~\eqref{eq:c-static} and \eqref{eq:c-nonstatic} is the thermal part $\tfrac32+2\ln2-63\zeta(3)/(4\pi^2)$, in which the terms with $\gamma_{\rm E}$ and $\zeta'(2)$ have canceled.

\textit{Third line.}---In dimensional regularization, $B_{\rm vac}/K^2=(g^2/12\pi^2)\ln K^2$ up to a constant, and a constant integrates to zero.
With $\omega_n=\pi nT$, the even $n$ are the bosonic and the odd $n$ the fermionic Matsubara frequencies at temperature $T$.
The standard sums $\sum_{n\,{\rm even}}\ln(\omega_n^2+k^2)=k/T+2\ln(1-\mathrm e^{-k/T})$ and $\sum_{n\,{\rm odd}}\ln(\omega_n^2+k^2)=k/T+2\ln(1+\mathrm e^{-k/T})$, each up to a constant, give
\begin{align}
 \sum_{n\in\mathbb Z}(-1)^n\ln(\omega_n^2+k^2)&=2\ln\tanh\frac k{2T}\notag\\
 &=-4\sum_{j=1,3,5,\ldots}\frac{\mathrm e^{-jk/T}}j.
\end{align}
The zero-point energies cancel between the even and odd $n$, so that the integral over $\bm k_\parallel$ converges.
With $\int\dd^2k_\parallel\;\mathrm e^{-jk/T}/(2\pi)^2=T^2/(2\pi j^2)$, the third line of Eq.~(20) is
\begin{align}
 &\frac T8\,\frac{g^2}{12\pi^2}\,(-4)\sum_{j=1,3,5,\ldots}\frac{T^2}{2\pi j^3}\notag\\
 &\qquad=\frac{Tm_E^{\prime\,2}}{16\pi}\biggl[-\frac2{\pi^2}\sum_{j=1,3,5,\ldots}\frac1{j^3}\biggr]
 =\frac{Tm_E^{\prime\,2}}{16\pi}\biggl[-\frac{7\zeta(3)}{4\pi^2}\biggr],
\end{align}
where $\sum_{j=1,3,5,\ldots}j^{-3}=\tfrac78\zeta(3)$.
This is $\sigma_{\rm vac}$ of Eq.~(24).

\section{Sums over the windings}

We write $\ell=2\beta$ for the period of the double cover.
In position space, the line that carries $\mathsf S$ has $k_z=0$ and propagates with $D_3(t,\bm r)=1/(4\pi\sqrt{t^2+\bm r^2})$, the two internal lines propagate with $\varDelta(x)=1/(4\pi^2x^2)$, and the factor $p_z^2$ of Eq.~(11) becomes $-\partial_z^2$.
The winding of this line is $a=(N+\tfrac12)\ell$, because the factor $(-1)^n$ in Eq.~(10) shifts it by $\beta$, and the relative winding of the two internal lines is $b=M\ell$, with $N,M\in\mathbb Z$.
The term with $M=0$ is the zero-temperature part, the third line of Eq.~(20).
For $M\neq0$, the three propagators give
\begin{align}
 &\int\!\dd t\,\dd^3y\;D_3(a-t,\bm y_\parallel)\,\varDelta(t,\bm y)\,\bigl(-\partial_z^2\varDelta\bigr)(b-t,\bm y)\notag\\
 &\qquad=\frac1{16\pi^3\,b^2\max(\abs{b},\abs{2a-b})}.
\end{align}
We obtain this result by integrating over $z$ first and then using prolate spheroidal coordinates with foci at $t=0$ and $t=b$.

The background enters through the phases of the charged lines.
The sum over $N$ at fixed $M\geqslant1$ is
\begin{equation}
 \sum_{k\equiv M+1\;(\mathrm{mod}\;2)}\frac{\mathrm e^{\mathrm ik\phi}}{\max(M,\abs{k})}=\frac{\sin M\phi}{M\sin\phi}+2C_M(\phi),
 \label{eq:winding-sum}
\end{equation}
where $k=2N+1-M$ and $C_M'(\phi)=-\cos M\phi/(2\sin\phi)$.
When the line that carries $\mathsf S$ is charged, the two ways of assigning the charges of the internal lines give the phases $\mathrm e^{\mathrm i(k\pm M)\phi}$, whose average is $\mathrm e^{\mathrm ik\phi}\cos M\phi$.
When it is neutral, the two charged internal lines give $\cos2M\phi$, independent of $k$.

To sum over $M$, we introduce an auxiliary angle $\theta$ and differentiate $\sum_{M\geqslant1}2\cos(M\theta)\,C_M(\phi)/M^2$ twice with respect to $\theta$ at fixed $\phi$, which gives an elementary function.
For $f_1$, we set $\theta=\phi$ after integrating back.
For $f_0$, the sum over $k$ carries no phase: the first term on the right-hand side of Eq.~\eqref{eq:winding-sum} tends to $1$, and the second diverges.
Subtracting the static divergence as described below leaves the convergent series
\begin{equation}
 \sum_{j\geqslant0}\biggl[\frac1{j+(M+1)/2}-\frac1{j+1}\biggr]=-\gamma_{\rm E}-\psi\biggl(\frac{M+1}2\biggr),
\end{equation}
where $\psi$ is the digamma function.
We replace $2C_M(\phi)$ by this sum and set $\theta=2\phi$ after integrating back.
In both cases, we insert a convergence factor $q^M$ with $0<q<1$ before differentiating and take $q\to1$ after summing.
Integrating twice gives the Clausen functions of Eqs.~(25) and (26).
The constants of integration follow from
\begin{equation}
 \sum_{M\geqslant1}\frac1{M^2}\,\psi\biggl(\frac{M+1}2\biggr)=-\zeta(2)\bigl(\gamma_{\rm E}+2\ln2\bigr)+\frac{21}8\zeta(3).
\end{equation}

For a static mode of Debye mass $m$, the sum over $N$ diverges logarithmically.
We subtract $1/(4\pi\abs{N}\ell)$ from the summand only for $N\neq0$ and add $\ln(T'/m)/(2\pi\ell)$ to the sum.
This corresponds to inserting the Debye mass in the static propagator.

For a charged mode of frequency $\omega$, subtracting the single insertion leaves
\begin{align}
 &\frac12\int_0^\infty\!\dd u\;\biggl[\ln\biggl(1+\frac1{u+x}\biggr)-\frac1{u+x}\biggr]\notag\\
 &\qquad=\frac12-\frac{1+x}2\ln\biggl(1+\frac1x\biggr)=\rho(x),
\end{align}
where $u=\bm k_\parallel^2/m_E^{\prime\,2}$ and $x=\omega^2/m_E^{\prime\,2}$.

\section{Closed form of the sum in Eq.~(27)}

The line of Fig.~1(b) has length $2\beta$.
For a charged gluon of frequency $\omega_n=(\pi n+\phi)T$ with $0<\phi<\pi$, the integration along the line and the integration over the momentum parallel to the plane give
\begin{align}
 \mathrm{Re}\biggl[\mathrm e^{-\mathrm i\phi}\!\int_0^{2\beta}\!\dd s\;(2\beta-s)\,\mathrm e^{\mathrm i\omega_ns}\biggr]&=\frac{2\beta\sin\phi}{\omega_n},\label{eq:wl-time}\\
 \int\!\frac{\dd^2k_\parallel}{(2\pi)^2}\biggl(\frac1{\bm k_\parallel^2+\omega_n^2}-\frac1{\bm k_\parallel^2+m_E^{\prime\,2}}\biggr)&=\frac1{4\pi}\ln\frac{m_E^{\prime\,2}}{\omega_n^2}.\label{eq:wl-mom}
\end{align}
The line that carries $\mathsf S$ supplies $(-1)^n$.
With this factor, the product of the two expressions equals $1/(2\pi T^2)$ times the $n$th summand of $J_{\rm c}$ in Eq.~(27).
Since $\sin\phi\sum_{n\in\mathbb Z}(-1)^n/(\pi n+\phi)=1$, the sum $J_{\rm c}$ of Eq.~(27) is
\begin{equation}
 \ln\frac{m_E^{\prime\,2}}{T^2}-2\sin\phi\sum_n\frac{(-1)^n\ln\abs{\pi n+\phi}}{\pi n+\phi}.
 \label{eq:J-sum}
\end{equation}
We separate even and odd $n$ and write $\alpha=\phi/2\pi$.
The four resulting sums have the form $\sum_{k\geqslant0}\ln[2\pi(k+a)]/(k+a)$ with $a=\alpha$, $1-\alpha$, $\tfrac12+\alpha$, and $\tfrac12-\alpha$ and with the signs $+$, $-$, $-$, and $+$.
We regularize them with the Hurwitz zeta function,
\begin{equation}
 \zeta(u,a)=\sum_{k\geqslant0}\frac1{(k+a)^u}=\frac1{u-1}+\sum_{k\geqslant0}\frac{(-1)^k}{k!}\gamma_k(a)(u-1)^k,
\end{equation}
where $\gamma_k(a)$ are the generalized Stieltjes constants and $\gamma_0(a)=-\psi(a)$.
The poles cancel among the four sums, and
\begin{align}
 &\sum_{n\in\mathbb Z}\frac{(-1)^n\ln\abs{\pi n+\phi}}{\pi n+\phi}\notag\\
 &\quad=\frac{\ln2\pi}{2\pi}\biggl[\psi(1-\alpha)-\psi(\alpha)\notag\\
 &\qquad\qquad+\psi\biggl(\dfrac12+\alpha\biggr)-\psi\biggl(\dfrac12-\alpha\biggr)\biggr]+\frac s{2\pi}\notag\\
 &\quad=\frac{\ln2\pi}{\sin\phi}+\frac s{2\pi},
\end{align}
with
\begin{equation}
 s=\gamma_1(\alpha)-\gamma_1(1-\alpha)+\gamma_1\biggl(\dfrac12-\alpha\biggr)-\gamma_1\biggl(\dfrac12+\alpha\biggr).
\end{equation}
Here we used $\psi(1-\alpha)-\psi(\alpha)=\pi\cot\pi\alpha$ and $\psi(\tfrac12+\alpha)-\psi(\tfrac12-\alpha)=\pi\tan\pi\alpha$.
Equation~\eqref{eq:J-sum} becomes $-2\ln(2\pi T/m_E')-(\sin\phi/\pi)\,s$, and
\begin{align}
 J&=-2\ln\frac{2\pi T}{m_E'}-\frac{\sin\phi}\pi\,s-\frac{\cos\phi}2\ln\abs{\lambda}\notag\\
 &\quad-\ln\biggl[\biggl(1+\dfrac{g^2}{24}\cot^2\dfrac\phi2\biggr)\biggl(1+\dfrac{g^2}{24}\tan^2\dfrac\phi2\biggr)\biggr].
\end{align}
For $\phi\to0$, the term with $n=0$ in Eq.~\eqref{eq:J-sum} and the first factor in the last logarithm combine into $\ln[m_E^{\prime\,2}/(\phi^2T^2+m_E^{\prime\,2})]\to0$ up to terms that vanish with $\phi$, and the remaining terms cancel: $J\to0$.
The same holds for $\phi\to\pi$ with $n=-1$ and the second factor.

\section{Gauge parameter}

In the background gauge with gauge parameter $\xi$, the free energy at a fixed background depends on $\xi$ away from the minima.
Let $V_{\rm plane}^{\rm vac}$ denote the vacuum graphs of Eq.~(7) at a fixed background field, which give $f_0+f_1$ after the Debye resummation.
We work to order $g^2$ at a fixed background with $0<\phi<\pi$ and $\lambda\neq0$ and take all derivatives with respect to $\xi$ at $\xi=1$, where the derivative of the gluon propagator is $K_\mu K_\nu/(K^2)^2$.

We first vary the gluon lines inside the two self-energies of Eq.~(7).
Let $Q$ and $Q'=Q+K$ be the momenta of the two internal lines, with $k_z=0$.
The sum over the colors of the internal lines lets us symmetrize under $Q\leftrightarrow-Q'$.
The integrand of $\partial_\xi B_h(K)/K^2$ is then proportional to
\begin{equation}
 \frac12\biggl(\frac{4p_z^2-Q^2}{Q^4Q'^2}+\frac{4p_z^2-Q'^2}{Q^2Q'^4}\biggr)
 =-\frac{\partial}{\partial p_z}\,\frac{p_z}{Q^2Q'^2}.
\end{equation}
The background shifts only the frequencies, so this total derivative with respect to $p_z$ integrates to zero.

Only the line that carries $\mathsf S$ therefore contributes.
Since $R_zK=K$ for $k_z=0$, varying its propagator inserts $K_\mu K_\nu/(K^2)^2$ into Eq.~(7).
The one-loop BRS identity~\cite{DGKA}, applied on the double cover, relates the longitudinal part of the self-energy to the slope of the one-loop potential,
\begin{equation}
 K_\mu\varPi^h_{\mu\nu}(K)K_\nu=-\frac{g^2}T\,hK_\tau\,\partial_\phi V_{\rm eff}^{(1)}.
\end{equation}
In Eq.~(7), the neutral component drops out and the two charged components contribute equally.
Relabeling $n\to-n$ for $h=+1$, we have $hK_\tau=-\omega_n$ for both, with $\omega_n=(\pi n+\phi)T$, and obtain
\begin{align}
 \partial_\xi V_{\rm plane}^{\rm vac}
 &=\frac{g^2}4\,\partial_\phi V_{\rm eff}^{(1)}\sum_{n\in\mathbb Z}(-1)^n\!\int\!\frac{\dd^2k_\parallel}{(2\pi)^2}\frac{\omega_n}{(\bm k_\parallel^2+\omega_n^2)^2}\notag\\
 &=\frac{g^2}{16\pi T\sin\phi}\,\partial_\phi V_{\rm eff}^{(1)}
 =\frac{Tm_E^{\prime\,2}}{16\pi}\,w.
\end{align}
Here the integral is $1/(4\pi\omega_n)$, and we used $\sin\phi\sum_{n\in\mathbb Z}(-1)^n/(\pi n+\phi)=1$ and the definition of $w$ below Eq.~(26).
The sum $f_0+f_1$ of Eq.~(14) thus changes by $(\xi-1)\,w$.

For the Wilson line, the same insertion replaces the first propagator in Eq.~\eqref{eq:wl-mom} by $\omega_n^2/(\bm k_\parallel^2+\omega_n^2)^2$, whose integral is $1/(4\pi)$.
With Eq.~\eqref{eq:wl-time}, this gives $\partial_\xi J=\sin\phi\sum_{n\in\mathbb Z}(-1)^n/(\pi n+\phi)=1$.
The two variations cancel in $f_0+f_1-wJ$ to first order in $\xi-1$.
This check does not cover the Debye resummation or the terms of second order in $\xi-1$.

\section{Debye correction between the minima and the range of validity of Eq.~(14)}

In the End~Matter, $x_i=\omega_i^2/m_E^{\prime\,2}$ with $\omega_1=2T\tan(\phi/2)$ and $\omega_2=2T\cot(\phi/2)$.
Near $\phi=0$ and $\pi$, respectively, $\omega_1$ and $\omega_2$ reproduce the frequencies $\phi T$ and $(\pi-\phi)T$ of the charged modes that become static there.
Each correction vanishes at the opposite minimum.
The factor $(-1)^n$ gives opposite signs, since these modes have $n=0$ and $n=\pm1$.
In the sums over the windings, this factor makes the line that carries $\mathsf S$ wind by an odd multiple of $\beta$, while the two internal lines differ in winding by a multiple of $2\beta$.

For $g\ll\phi$ and $g\ll\pi-\phi$, the leading logarithm in the brackets of Eq.~(14) is $[\lambda(\phi)+2w(\phi)]\ln(T/m_E')$, which interpolates between the two minima.
For $\lambda(\phi)<0$, that is, for $0.211<\phi/\pi<0.789$, Fig.~4 of the Letter shows the real part.
At $\lambda(\phi)=0$, the neutral component is not screened and $J$ diverges logarithmically.
The narrow dips in Fig.~4 thus lie outside the range of validity.
The center transformation $\phi\to\phi+2\pi$, combined with the exchange of the two eigenvalues of $P$, $\phi\to-\phi$, extends Eq.~(14) to $\pi<\phi\leqslant2\pi$ via $\phi\to2\pi-\phi$.

\section{Potential difference for a fixed background field and a fixed Polyakov loop}

As $\phi\to0,\pi$, $J\to0$ while $w\to\pm1$, so the term $-wJ$ in Eq.~(14) vanishes.
The difference $-4\sigma$ [Eq.~(13)] is therefore the same whether the background field or the Polyakov loop is held fixed.

\section{Signs of the color components for general $N_c$}

At a one-loop minimum, $P=\mathrm e^{\mathrm i\pi j/N_c}\diag(\bm1_{N_c-k},-\bm1_k)$ (End~Matter). Each of the $N_c^2-1$ color components of the static electric field corresponds to a pair of eigenvalues $(\lambda_a,\lambda_b)$ of $P$, with $a=b$ for the diagonal components, and the ratio $\lambda_a/\lambda_b$ plays the role of the sign $\mathrm e^{\mathrm ih\phi}$ in Eq.~(9): $+1$ (even under reflection) for equal signs and $-1$ (odd) otherwise.
Since $2k(N_c-k)$ components are odd, the sum of the signs is $(N_c^2-1)-4k(N_c-k)=(N_c-2k)^2-1$, that is, $\abs{\tr P}^2-1=\tr_{\rm adj}P$, and Eq.~(9) holds for all $N_c$.

\section{One-point function at the one-loop minima}

To compare the free energies at the one-loop minima for general $N_c$ (End~Matter), we show that the one-point function of $a_\tau$ vanishes at each of them.
Let $P$ be such a minimum, so that $P^2$ is a center element, and write $P=\diag(\mathrm e^{\mathrm i\phi_a})$ with $\sum_a\phi_a=0$.
Charge conjugation, $A_\mu\mapsto-A_\mu^{\mathsf T}$, preserves the action and Eq.~(2) and maps $\phi_a\mapsto-\phi_a$.
The center transformation $\Omega(\tau)=\diag(\mathrm e^{2\mathrm i\phi_a\tau/\beta})$, with $\Omega(\tau+\beta)=P^2\Omega(\tau)$, shifts each phase by $2\phi_a$ and restores the background.
The combined transformation reverses the diagonal components of $a_\tau$, and global gauge transformations commuting with $P$ require the one-point function to be diagonal.
It therefore vanishes to all orders.

\end{document}